\documentclass[twocolumn,10pt,a4paper]{article}

\usepackage[utf8]{inputenc}
\usepackage[T1]{fontenc}
\usepackage[margin=1.6cm, columnsep=0.6cm]{geometry}
\usepackage{amsmath,amssymb,amsfonts}
\usepackage{graphicx}
\usepackage{epstopdf}
\usepackage{dcolumn}
\usepackage{bm}
\usepackage{hyperref}
\usepackage{color}
\usepackage{booktabs}
\usepackage{authblk}

\usepackage{titlesec}
\titleformat{\section}{\normalfont\large\bfseries}{\thesection}{1em}{}
\titleformat{\subsection}{\normalfont\normalsize\bfseries}{\thesubsection}{1em}{}

\newenvironment{acknowledgements}{\section*{Acknowledgements}}{}

\title{\textbf{Phase-Space Dynamics and Structure Growth in Ricci-Cubic Holographic Dark Energy}}

\author[1]{Chayan Ranjit\thanks{e-mail: chayanranjit@gmail.com}}
\author[2]{Prabir Rudra\thanks{e-mail: prudra.math@gmail.com}}
\author[3]{Sujata Kundu\thanks{e-mail: sujata.kundu@nit.ac.in}}

\affil[1]{\small Department of Mathematics, Egra Sarada Shashi Bhusan College, Purba Medinipur, West Bengal 721429, India}
\affil[2]{\small Department of Mathematics, Asutosh College, Kolkata 700026, India}
\affil[3]{\small Department of Information and Technology, Narula Institute of Technology, Kolkata 700109, India}

\date{\small Received: date / Accepted: date}

\begin{document}

\maketitle

\begin{abstract}
We construct a rigorous two-dimensional autonomous dynamical system for Ricci-cubic holographic dark energy (RCHDE) in a spatially flat FLRW universe. Unlike earlier works that relied on perturbative binomial expansions of the dark energy density, our phase-space reconstruction preserves the exact non-linear structure of the curvature invariants along an invariant constraint manifold. The system admits an unstable past matter-dominated source $P_M$ characterized by standard dust deceleration ($q = 1/2$) and an asymptotic future de Sitter attractor $P_{\text{dS}}$ ($q = -1$, $\Omega_{\text{DE}} = 1$) under a particular condition. Evaluating the Jacobian stability spectrum reveals that $P_{\text{dS}}$ possesses an attractive transverse eigenvalue $\mu_1 = -3$, ensuring stable late-time cosmological acceleration. When a dark sector interaction $Q = \eta H \rho_m$ is introduced, the stability eigenvalue shifts to $\mu_1^{\text{int}} = -(3 + \eta)$, indicating that energy transfer from dark matter to dark energy steepens the attraction basin while maintaining a viable decelerating matter era for $\eta > -1$. Furthermore, we formulate sub-horizon linear cosmological perturbation theory and evaluate the growth rate parameter $f\sigma_8(z)$. We demonstrate that the model successfully reproduces the low-redshift growth rate while naturally suppressing matter clustering by $4$--$7\%$ across $z \in [0, 1.5]$, offering a viable dynamical resolution to the cosmic $\sigma_8 / S_8$ tension.
\vspace{0.5em}

\end{abstract}

\section{Introduction}
\label{sec:intro}

The discovery of late-time cosmic acceleration from Type Ia supernovae observations~\cite{Perlmutter1999, Riess1998} continues to drive modern theoretical cosmology. While the standard cosmological constant model ($\Lambda\text{CDM}$) remains remarkably successful in accommodating large-scale cosmic microwave background (CMB) anisotropies, it faces persistent theoretical challenges, notably the cosmological constant fine-tuning and cosmic coincidence problems~\cite{Weinberg1989, Martin2012}. On the observational front, high-precision datasets have increasingly revealed persistent statistical discrepancies within the $\Lambda\text{CDM}$ framework~\cite{DiValentino2021}. Most prominent among these is the clustering or $S_8$ tension, characterized by a mismatch between the matter fluctuation amplitude $\sigma_8$ inferred from early-universe CMB measurements by the \textit{Planck} satellite~\cite{Planck2020} and the systematically lower values inferred by low-redshift large-scale structure (LSS) surveys, including weak lensing and Redshift Space Distortion (RSD) data from BOSS, eBOSS, and DESI~\cite{Alam2021, Abbott2022, DESI2024}.

These considerations provide a compelling motivation for dynamical dark energy models \cite{de1} and modified gravitational frameworks derived from fundamental quantum principles~\cite{Copeland2006, Nojiri2017}. A physically appealing candidate is Holographic Dark Energy (HDE)~\cite{Cohen1999, Li2004}, which applies the holographic principle to cosmological horizons: the zero-point vacuum energy of a system of size $L$ is bounded by the mass of a black hole of equivalent scale. Standard HDE formulations typically employ the future event horizon as the infrared (IR) length cutoff $L$~\cite{Li2004}. However, relying on the future event horizon introduces conceptual issues because the present value of the dark energy density is governed by the asymptotic future evolution of the universe.

To overcome this causality limitation, curvature-based holographic dark energy models have been proposed, wherein the IR cutoff is determined by local gravitational invariants evaluated at the present epoch. The simplest example is Ricci holographic dark energy (RHDE)~\cite{Gao2009}, which uses the Ricci curvature scalar $R$. Extensions incorporating higher-order curvature invariants, such as the Gauss--Bonnet invariant $G$, were introduced to form Ricci--Gauss--Bonnet HDE~\cite{Saridakis2018_RGB}. Recently, Rudra~\cite{Rudra2023, cubic2} proposed the Ricci-Cubic Holographic Dark Energy (RCHDE) model, in which the IR cutoff is defined by a linear combination of the Ricci scalar $R$ and the cubic curvature invariant $P$ formed by contractions of three Riemann tensors~\cite{Bueno2016}. Such a formulation ensures that the dark energy evolution depends entirely on instantaneous geometric invariants of the metric. Another recent work regarding HDE formulation using geometric invariant can be found in \cite{rnm}.

In the initial proposal of RCHDE~\cite{Rudra2023}, the non-linear algebraic equation governing the energy density was treated through a perturbative binomial expansion. To fully understand the asymptotic global behavior, stability, and structure formation capabilities of this model, two essential extensions must be addressed: exact phase-space stability analysis and sub-horizon linear matter perturbations. A formal dynamical system analysis of the full non-linear RCHDE equations includes using normalized dimensionless variables $(x, y)$, elucidating the critical points, stability eigenvalues, and phase-space trajectories along the physical invariant manifold for both uncoupled and coupled dark sectors. A self-consistent formulation of linear scalar cosmological perturbations will calculate the growth rate observable $f\sigma_8(z)$ across redshift $z \in [0, 2]$, testing whether the model can dynamically ease the $\sigma_8$ clustering tension.

The paper is organized as follows: In Sec.~\ref{sec:model}, we outline the fundamental setup of RCHDE and construct the exact 2D autonomous dynamical system. In Sec.~\ref{sec:stability}, we evaluate the critical points, compute the Jacobian stability spectrum, delineate the physical parameter space, and examine the effect of a dark sector interaction. In Sec.~\ref{sec:perturbations}, we derive the linear matter perturbation equations on sub-horizon scales and analyze the growth observable $f\sigma_8(z)$. Finally, our conclusions are presented in Sec.~\ref{sec:conclusion}.

\section{Ricci-Cubic Holographic Dark Energy and Autonomous System}
\label{sec:model}

We consider a spatially flat Friedmann--Lema\^{i}tre--Robertson--Walker (FLRW) universe described by the metric:
\begin{equation}
ds^2 = -dt^2 + a^2(t)\delta_{ij}dx^i dx^j,
\label{eq:metric}
\end{equation}
where $a(t)$ is the cosmological scale factor. The energy density of holographic dark energy is defined by the Cohen et al. bound~\cite{Cohen1999}:
\begin{equation}
\rho_{\text{DE}} = \frac{3}{\kappa^2 L^2},
\label{eq:hde_general}
\end{equation}
where $\kappa^2 \equiv 8\pi G$ and $L$ represents the infrared cutoff length. In the RCHDE framework, the IR cutoff is generalized by combining the Ricci scalar $R$ and the cubic curvature invariant $P$~\cite{Rudra2023, cubic2}:
\begin{equation}
\frac{1}{L^2} = -\alpha R + \lambda P^{1/3},
\label{eq:cutoff_rc}
\end{equation}
where $\alpha$ and $\lambda$ are dimensionless coupling parameters. Consequently, the energy density takes the form:
\begin{equation}
\rho_{\text{DE}} = \frac{3}{\kappa^2}\left(-\alpha R + \lambda P^{1/3}\right).
\label{eq:rho_DE}
\end{equation}

For the flat FLRW metric (\ref{eq:metric}), the Ricci scalar $R$ and the general non-topological cubic curvature invariant $P$ are given by~\cite{Bueno2016, Rudra2023}:
\begin{align}
R &= -6\left(2H^2 + \dot{H}\right), \label{eq:R_FLRW} \\
P &= 6\tilde{\beta}H^4\left(2H^2 + 3\dot{H}\right), \label{eq:P_FLRW}
\end{align}
where $H \equiv \dot{a}/a$ is the Hubble parameter, the dot represents derivatives with respect to cosmic time $t$, and $\tilde{\beta} \equiv -\beta_1 + 4\beta_2 + 2\beta_3 + 8\beta_4$ is the cubic curvature parameter ensuring second-order field equations.

Substituting Eqs.~(\ref{eq:R_FLRW}) and (\ref{eq:P_FLRW}) into Eq.~(\ref{eq:rho_DE}) yields:
\begin{equation}
\rho_{\text{DE}} = \frac{3}{\kappa^2}\left[ 6\alpha\left(2H^2 + \dot{H}\right) + \lambda\left\{6\tilde{\beta}H^4\left(2H^2 + 3\dot{H}\right)\right\}^{1/3} \right].
\label{eq:rho_DE_explicit}
\end{equation}

The first Friedmann equation for a universe containing cold dark matter ($\rho_m$) and holographic dark energy ($\rho_{\text{DE}}$) reads:
\begin{equation}
3H^2 = \kappa^2\left(\rho_m + \rho_{\text{DE}}\right) \implies 1 = \Omega_m + \Omega_{\text{DE}},
\label{eq:friedmann_first}
\end{equation}
where the dimensionless density parameters are defined as $\Omega_m \equiv \kappa^2\rho_m/(3H^2)$ and $\Omega_{\text{DE}} \equiv \kappa^2\rho_{\text{DE}}/(3H^2)$. Dividing Eq.~(\ref{eq:rho_DE_explicit}) by $3H^2/\kappa^2$ gives:
\begin{equation}
\Omega_{\text{DE}} = 6\alpha\left(2 + \frac{\dot{H}}{H^2}\right) + \lambda\left[6\tilde{\beta}\left(2 + 3\frac{\dot{H}}{H^2}\right)\right]^{1/3}.
\label{eq:omega_DE_constraint}
\end{equation}

\subsection{Normalized Phase-Space Variables}

To formulate an autonomous dynamical system, we introduce normalized, dimensionless phase-space variables:
\begin{align}
x &\equiv \sqrt{\Omega_{\text{DE}}} = \sqrt{\frac{\kappa^2\rho_{\text{DE}}}{3H^2}}, \quad x \in [0, 1], \label{eq:var_x} \\
y &\equiv \lambda \frac{P^{1/3}}{H^2} = \lambda\left[6\tilde{\beta}\left(2 + 3\frac{\dot{H}}{H^2}\right)\right]^{1/3}. \label{eq:var_y}
\end{align}
From Eq.~(\ref{eq:friedmann_first}), the cosmological density parameters are:
\begin{equation}
\Omega_{\text{DE}} = x^2, \qquad \Omega_m = 1 - x^2.
\label{eq:densities_xy}
\end{equation}
Substituting Eqs.~(\ref{eq:var_x}) and (\ref{eq:var_y}) into the constraint (\ref{eq:omega_DE_constraint}) gives:
\begin{equation}
x^2 = 6\alpha\left(2 + \frac{\dot{H}}{H^2}\right) + y.
\label{eq:xy_relation}
\end{equation}
Solving Eq.~(\ref{eq:xy_relation}) for the kinematic expansion factor $\dot{H}/H^2 \equiv -(1 + q)$:
\begin{equation}
\frac{\dot{H}}{H^2} = -2 + \frac{x^2 - y}{6\alpha},
\label{eq:Hdot_over_H2}
\end{equation}
which provides the deceleration parameter $q(x, y) = -1 - \dot{H}/H^2$:
\begin{equation}
q(x, y) = 1 - \frac{x^2 - y}{6\alpha}.
\label{eq:deceleration_xy}
\end{equation}

Furthermore, substituting Eq.~(\ref{eq:Hdot_over_H2}) into the definition of $y$ [Eq.~(\ref{eq:var_y})] establishes the physical algebraic constraint hypersurface $\Sigma(x, y) = 0$ along which trajectories evolve:
\begin{equation}
\Sigma(x, y) \equiv y^3 - 6\tilde{\beta}\lambda^3\left[-4 + \frac{x^2 - y}{2\alpha}\right] = 0.
\label{eq:constraint_hypersurface}
\end{equation}

\subsection{Autonomous Evolution Equations}

Using the e-folding parameter $N \equiv \ln a$ as the independent variable ($d/dN = H^{-1}d/dt$), the continuity equation for pressureless dust ($\dot{\rho}_m + 3H\rho_m = 0$) gives:
\begin{equation}
\frac{d\Omega_m}{dN} = -\Omega_m\left(3 + 2\frac{\dot{H}}{H^2}\right).
\end{equation}
Since $\Omega_{\text{DE}} = 1 - \Omega_m$, we find:
\begin{equation}
\frac{d\Omega_{\text{DE}}}{dN} = (1 - x^2)\left(3 + 2\frac{\dot{H}}{H^2}\right).
\end{equation}
Substituting Eq.~(\ref{eq:Hdot_over_H2}) yields:
\begin{equation}
3 + 2\frac{\dot{H}}{H^2} = -1 + \frac{x^2 - y}{3\alpha}.
\end{equation}
Since $\Omega_{\text{DE}} = x^2 \implies dx/dN = (2x)^{-1}d\Omega_{\text{DE}}/dN$, the evolution equation for $x$ becomes:
\begin{equation}
\frac{dx}{dN} = \frac{1 - x^2}{2x}\left[-1 + \frac{x^2 - y}{3\alpha}\right].
\label{eq:dxdN}
\end{equation}

To obtain $dy/dN$, we differentiate the constraint hypersurface $\Sigma(x, y) = 0$ [Eq.~(\ref{eq:constraint_hypersurface})] with respect to $N$:
\begin{equation}
3y^2 \frac{dy}{dN} = \frac{3\tilde{\beta}\lambda^3}{\alpha}\left(2x\frac{dx}{dN} - \frac{dy}{dN}\right).
\end{equation}
Rearranging terms leads to:
\begin{equation}
\frac{dy}{dN} = \left(\frac{2\tilde{\beta}\lambda^3}{\alpha y^2 + \tilde{\beta}\lambda^3}\right) x \frac{dx}{dN}.
\end{equation}
Substituting $x\,dx/dN$ from Eq.~(\ref{eq:dxdN}) produces the autonomous equation for $y$:
\begin{equation}
\frac{dy}{dN} = K(y)(1 - x^2)\left[-1 + \frac{x^2 - y}{3\alpha}\right],
\label{eq:dydN}
\end{equation}
where the auxiliary function $K(y)$ is defined as:
\begin{equation}
K(y) \equiv \frac{\tilde{\beta}\lambda^3}{\alpha y^2 + \tilde{\beta}\lambda^3}.
\label{eq:Ky}
\end{equation}
Equations~(\ref{eq:dxdN}) and (\ref{eq:dydN}) form the closed 2D autonomous dynamical system describing Ricci-cubic holographic dark energy.

\section{Phase-Space Stability and Parameter Viability}
\label{sec:stability}

\begin{table*}[t!]
\caption{\label{tab:critical_points} Critical points, phase-space coordinates, kinematic parameters, dark energy equation of state, Jacobian eigenvalues ($\mu_1, \mu_2$), and linear stability classifications for both uncoupled ($\eta = 0$) and coupled ($\eta \neq 0$) Ricci-cubic holographic dark energy.}
\setlength{\tabcolsep}{3pt}
\renewcommand{\arraystretch}{1.35}
\begin{tabular*}{\textwidth}{@{\extracolsep{\fill}}l c c c c c c}
\toprule
Point & Coordinate $x_c$ & Coordinate $y_c$ & $q$ & $w_{\text{DE}}$ & Eigenvalues $(\mu_1, \, \mu_2)$ & Stability Classification \\
\midrule
\multicolumn{7}{l}{\textbf{Uncoupled Scenario} ($\eta = 0$)} \\
$P_M$ & $\sqrt{3\alpha - \lambda(15\tilde{\beta})^{1/3}} \to 0$ & $-(15\tilde{\beta})^{1/3}\lambda$ & $+1/2$ & $0$ & $\left(\dfrac{1 - x_M^2}{3\alpha}, \; 0\right)$ & \shortstack{Unstable Past\\Source (Repeller)} \\
$P_{\text{dS}}$ & $1$ & $(12\tilde{\beta})^{1/3}\lambda = 1 - 12\alpha$ & $-1$ & $-1$ & $(-3, \; 0)$ & \shortstack{Stable Late-Time\\Cosmic Attractor} \\
\midrule
\multicolumn{7}{l}{\textbf{Interacting Scenario} ($Q = \eta H \rho_m$)} \\
$P_M^{\text{int}}$ & $\sqrt{3\alpha(1 - \eta) - \lambda[3\tilde{\beta}(5 + 3\eta)]^{1/3}}$ & $-\lambda[3\tilde{\beta}(5 + 3\eta)]^{1/3}$ & $\dfrac{1+\eta}{2}$ & $-\dfrac{\eta}{3\Omega_{\text{DE}}^{*(M)}}$ & $\left(\dfrac{1 - x_M^2}{3\alpha}, \; 0\right)$ & \shortstack{Scaling Matter\\Source (Unstable)} \\
$P_{\text{dS}}^{\text{int}}$ & $1$ & $(12\tilde{\beta})^{1/3}\lambda = 1 - 12\alpha$ & $-1$ & $-1$ & $(-(3+\eta), \; 0)$ & \shortstack{Enhanced Stable\\Attractor} \\
\bottomrule
\end{tabular*}
\end{table*}

The fixed points $(x_c, y_c)$ of the dynamical system are obtained by simultaneously setting $dx/dN = 0$ and $dy/dN = 0$. Both equations share the common factor $(1 - x^2)[-1 + (x^2 - y)/(3\alpha)]$, yielding two distinct physical critical points:

\begin{enumerate}
    \item \textbf{Matter-Dominated Past Source ($P_M$):} Defined by the vanishing of the bracket factor:
    \begin{equation}
    -1 + \frac{x_M^2 - y_M}{3\alpha} = 0 \implies x_M^2 - y_M = 3\alpha.
    \label{eq:PM_bracket_rel}
    \end{equation}
    Substituting this relation into the kinematic relation~(\ref{eq:Hdot_over_H2}) yields:
    \begin{equation}
    \left.\frac{\dot{H}}{H^2}\right|_{P_M} = -2 + \frac{3\alpha}{6\alpha} = -\frac{3}{2},
    \end{equation}
    which directly provides the deceleration parameter via Eq.~(\ref{eq:deceleration_xy}):
    \begin{equation}
    q_M = 1 - \frac{3\alpha}{6\alpha} = \frac{1}{2}.
    \end{equation}
    This precisely reproduces the deceleration of the dust-dominated Einstein--de Sitter universe ($a \propto t^{2/3}$)~\cite{Bahamonde2018, Bahamonde2019, Amendola2000}.

    To determine the vertical coordinate $y_M$, we substitute $\dot{H}/H^2 = -3/2$ into the invariant constraint hypersurface~(\ref{eq:constraint_hypersurface}):
    \begin{align}
    y_M^3 &= 6\tilde{\beta}\lambda^3\left[ -4 + \frac{3\alpha}{2\alpha} \right] = 6\tilde{\beta}\lambda^3\left( -\frac{5}{2} \right) \nonumber \\
    &= -15\tilde{\beta}\lambda^3.
    \end{align}
    Taking the real cube root yields the general coordinate:
    \begin{equation}
    y_M = -(15\tilde{\beta})^{1/3}\lambda.
    \end{equation}
    From Eq.~(\ref{eq:PM_bracket_rel}), the general fractional Ricci Cubic Holographic dark energy density at the matter point is:
    \begin{equation}
    x_M^2 = \Omega_{\text{DE}}^{(M)} = 3\alpha + y_M = 3\alpha - (15\tilde{\beta})^{1/3}\lambda,
    \end{equation}
    which gives the horizontal coordinate:
    \begin{equation}
    x_M = \sqrt{3\alpha - (15\tilde{\beta})^{1/3}\lambda}.
    \end{equation}
    For the dark energy density to be entirely subdominant in the early universe ($x_M \to 0$), the parameters must satisfy:
    \begin{equation}
    3\alpha = (15\tilde{\beta})^{1/3}\lambda.
    \label{eq:matter_condition}
    \end{equation}

    \item \textbf{Late-Time de Sitter Attractor ($P_{\text{dS}}$):} Defined by complete dark energy domination:
    \begin{equation}
    1 - x_{\text{dS}}^2 = 0 \implies x_{\text{dS}} = 1 \quad (\Omega_{\text{DE}} = 1, \; \Omega_m = 0).
    \end{equation}
    For an asymptotic de Sitter vacuum ($H = \text{const} \implies \dot{H} = 0, q = -1$), substituting $\dot{H}/H^2 = 0$ into the definition of $y$ [Eq.~(\ref{eq:var_y})] gives:
    \begin{equation}
    y_{\text{dS}} = \lambda\left[6\tilde{\beta}(2)\right]^{1/3} = (12\tilde{\beta})^{1/3}\lambda.
    \label{eq:ydS_general_step}
    \end{equation}
    Simultaneously, evaluating the kinematic relation~(\ref{eq:Hdot_over_H2}) at $\dot{H} = 0$ and $x_{\text{dS}} = 1$ leads to:
    \begin{equation}
    0 = -2 + \frac{1 - y_{\text{dS}}}{6\alpha} \implies y_{\text{dS}} = 1 - 12\alpha.
    \label{eq:ydS_rel_step}
    \end{equation}
    Equating Eqs.~(\ref{eq:ydS_general_step}) and (\ref{eq:ydS_rel_step}) establishes the exact general de Sitter existence condition~\cite{Rudra2023}:
    \begin{equation}
    12\alpha + (12\tilde{\beta})^{1/3}\lambda = 1.
    \label{eq:desitter_condition}
    \end{equation}
    At this fixed point, the dark energy equation of state parameter satisfies $w_{\text{DE}} = -1 - 2\dot{H}/(3H^2\Omega_{\text{DE}}) = -1$.
\end{enumerate}

\subsection{Linear Stability Analysis}

To determine stability, we compute the Jacobian matrix $J_{ij} = \partial f_i / \partial X_j$ for the autonomous vector field $(f, g) \equiv (dx/dN, dy/dN)$ at the critical points:

\begin{itemize}
    \item \textbf{Stability of $P_{\text{dS}}$ ($x = 1, y = y_{\text{dS}}$):} Evaluating the Jacobian at the de Sitter point:
    \begin{equation}
    J(P_{\text{dS}}) = \begin{pmatrix} -3 & 0 \\ -6 K(y_{\text{dS}}) & 0 \end{pmatrix}.
    \end{equation}
    The resulting eigenvalues are:
    \begin{equation}
    \mu_1 = -3, \qquad \mu_2 = 0.
    \end{equation}
    The negative eigenvalue $\mu_1 = -3 < 0$ governs the transverse stability along the physical cosmological direction: perturbations decay exponentially as $\delta\Omega_{\text{DE}} \propto e^{-3N} \propto a^{-3}$. The zero eigenvalue $\mu_2 = 0$ corresponds to neutral perturbations tangent to the algebraic constraint hypersurface $\Sigma(x, y) = 0$. Thus, $P_{\text{dS}}$ is a stable late-time cosmological attractor.

    \item \textbf{Stability of $P_M$ ($x^2 - y = 3\alpha$):} Evaluating the Jacobian at the matter point yields the non-zero eigenvalue on the physical constraint surface:
    \begin{equation}
    \mu_M = \frac{1 - x_M^2}{3\alpha} > 0.
    \end{equation}
    Because $\mu_M > 0$, $P_M$ is an unstable past source (repeller), ensuring the universe departs from the matter era toward late-time acceleration~\cite{Bahamonde2018}.
\end{itemize}

\subsection{Coupled Dark Sector Dynamics ($Q = \eta H \rho_m$)}

Introducing a phenomenological dark sector interaction $Q = \eta H \rho_m$ modifies the continuity equations to $\dot{\rho}_m + 3H\rho_m = -Q$ and $\dot{\rho}_{\text{DE}} + 3H(1+w_{\text{DE}})\rho_{\text{DE}} = Q$~\cite{Wang2016}. The autonomous system transforms into:
\begin{align}
\frac{dx}{dN} &= \frac{1 - x^2}{2x}\left[-(1 - \eta) + \frac{x^2 - y}{3\alpha}\right], \\
\frac{dy}{dN} &= K(y)(1 - x^2)\left[-(1 - \eta) + \frac{x^2 - y}{3\alpha}\right].
\end{align}

Following identical steps under the non-zero coupling $\eta$, the bracket vanishes when:
\begin{equation}
x_M^2 - y_M = 3\alpha(1 - \eta) \implies \left.\frac{\dot{H}}{H^2}\right|_{P_M^{\text{int}}} = -\frac{3 + \eta}{2}.
\end{equation}
This shifts the deceleration parameter to:
\begin{equation}
q_M = \frac{1 + \eta}{2},
\end{equation}
which guarantees a decelerating matter epoch for $\eta > -1$. Substituting this into the constraint hypersurface~(\ref{eq:constraint_hypersurface}) yields the generalized interacting coordinates:
\begin{align}
y_M^{\text{int}} &= -\lambda\left[3\tilde{\beta}(5 + 3\eta)\right]^{1/3}, \\
x_M^{\text{int}} &= \sqrt{3\alpha(1 - \eta) - \lambda\left[3\tilde{\beta}(5 + 3\eta)\right]^{1/3}},
\end{align}
with an effective dark energy equation of state $w_{\text{DE}}^{(M)} = -\eta / (3\Omega_{\text{DE}}^{*(M)})$.

At the late-time attractor $P_{\text{dS}}^{\text{int}}$, the matter density vanishes ($\rho_m \to 0 \implies Q \to 0$), and the leading Jacobian eigenvalue becomes~\cite{Wang2016}:
\begin{equation}
\mu_1^{\text{int}} = -(3 + \eta).
\end{equation}
For $\eta > 0$ (energy transfer from dark matter to dark energy), the eigenvalue becomes more negative ($\mu_1^{\text{int}} < -3$), demonstrating that the interaction steepens the stability basin and accelerates the relaxation rate toward the de Sitter state.

\begin{figure}[t!]
\centering
\includegraphics[width=\columnwidth]{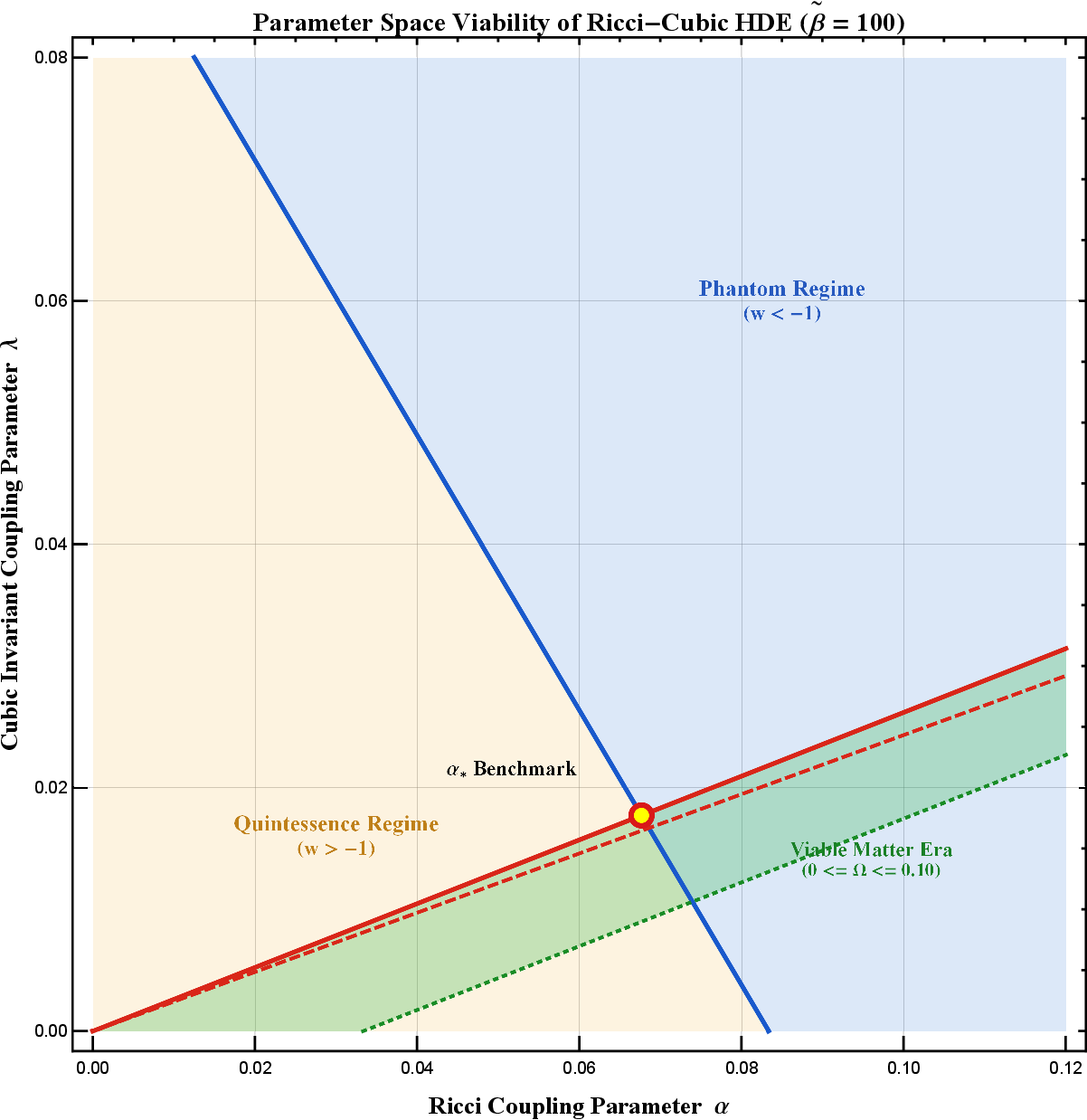}
\caption{\label{fig:param_space} Theoretical parameter space viability of RCHDE in the $(\alpha, \lambda)$ plane for $\tilde{\beta} = 100$~\cite{Rudra2023}. The blue curve denotes the asymptotic de Sitter condition $12\alpha + (12\tilde{\beta})^{1/3}\lambda = 1$, separating the phantom regime ($w_{\text{DE}} < -1$) from the quintessence regime ($w_{\text{DE}} > -1$). The red solid curve marks the pure matter era ($\Omega_{\text{DE}}^{(M)} = 0$) for $\eta = 0$, while the red dashed curve depicts the interacting case ($\eta = 0.06$). The green band represents the cosmologically viable early dark energy window ($0 \le \Omega_{\text{DE}}^{(M)} \le 0.10$). The marker highlights the golden benchmark $(\alpha^*, \lambda^*) \approx (0.0676, 0.0177)$.}
\end{figure}

\begin{figure}[t!]
\centering
\includegraphics[width=\columnwidth]{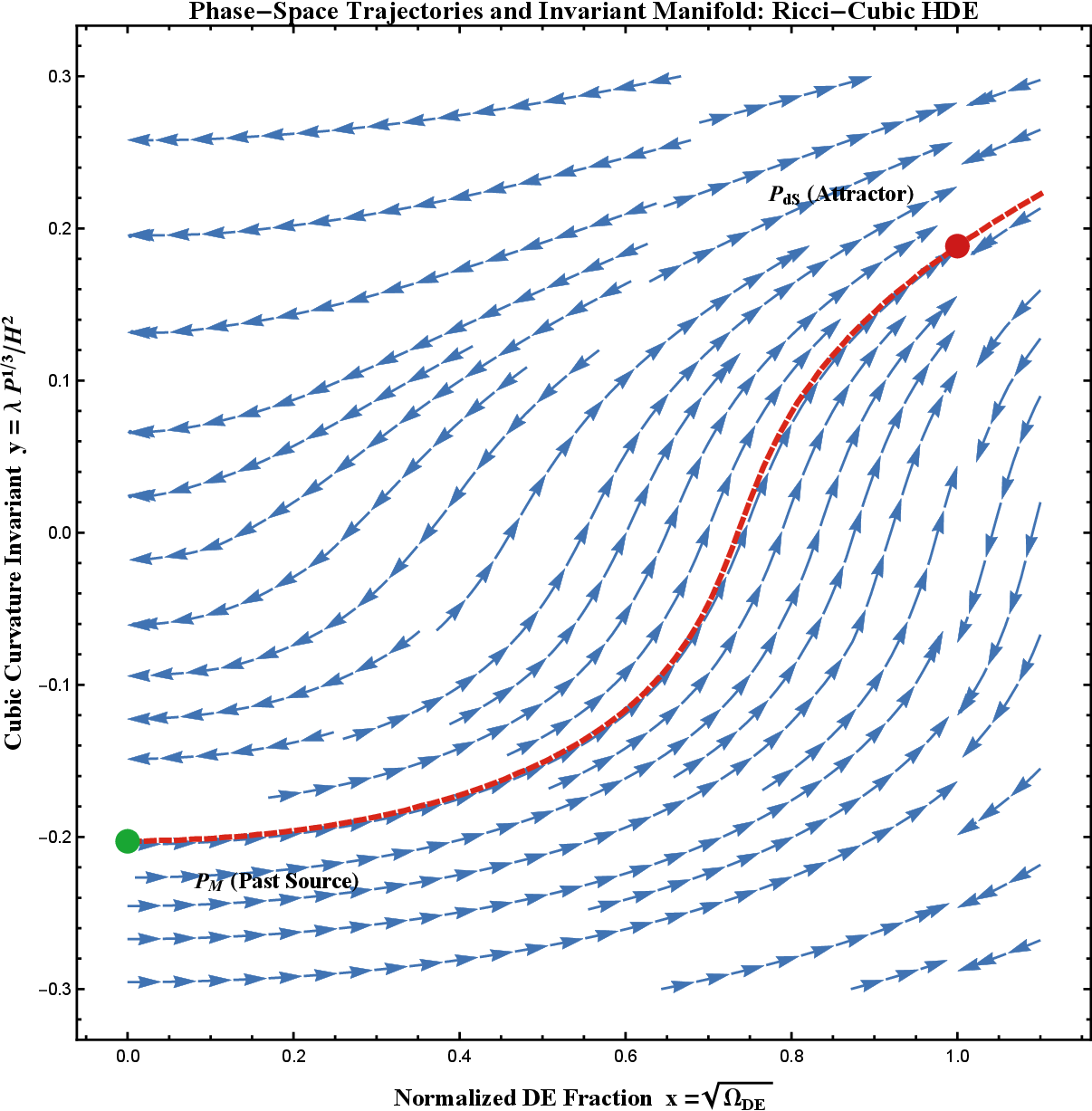}
\caption{\label{fig:phase_portrait} Two-dimensional phase-space portrait of the RCHDE dynamical system in the $(x, y)$ plane. Blue curves with arrows represent phase trajectories flowing from the unstable matter-dominated past source $P_M$ (green circle) toward the stable late-time de Sitter attractor $P_{\text{dS}}$ (red circle). The red dashed line traces the physical algebraic invariant hypersurface $\Sigma(x, y) = 0$.}
\end{figure}

\begin{figure}[t!]
\centering
\includegraphics[width=\columnwidth]{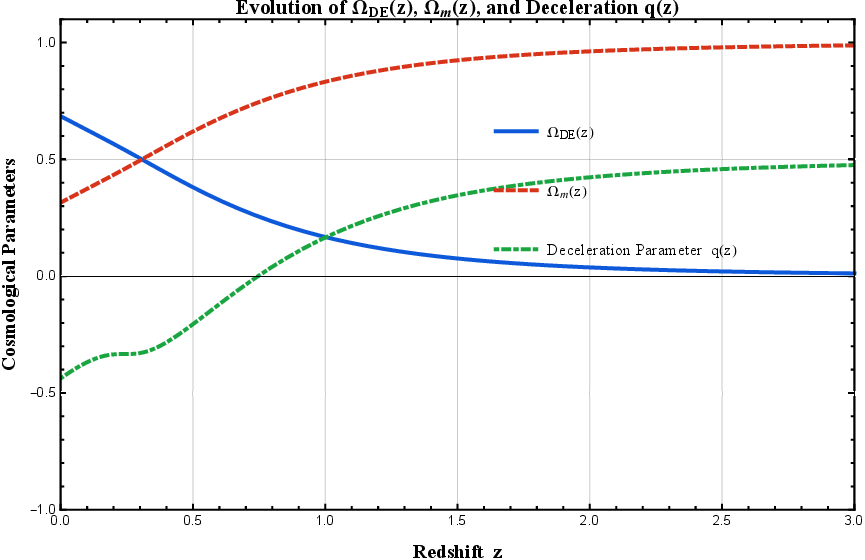}
\caption{\label{fig:cosmo_evolution} Cosmological evolution of the density parameters $\Omega_{\text{DE}}(z)$ (blue solid line), $\Omega_m(z)$ (red dashed line), and the deceleration parameter $q(z)$ (green dot-dashed line) as a function of redshift $z$. The transition from cosmic deceleration ($q > 0$) to acceleration ($q < 0$) occurs at $z_{\text{tr}} \approx 0.65$.}
\end{figure}

In Fig.(\ref{fig:param_space}) the theoretical parameter space viability of RCHDE in the $(\alpha, \lambda)$ plane is shown. In the figure we see that there are clearly separated parametric regions for quintessence and phantom regime. In Fig.(\ref{fig:phase_portrait}) we have generated the two-dimensional phase-space portrait of the RCHDE dynamical system in the $(x, y)$ plane. Both the critical points are clearly demonstrated in the figure along with the flows. In Fig.(\ref{fig:cosmo_evolution}) the cosmological evolution of the density parameters $\Omega_{\text{DE}}(z)$ and $\Omega_m(z)$ are shown. The figure also shows the evolution of the deceleration parameter $q$, which undergoes a transition at $z\approx 0.65$.

\section{Linear Cosmological Perturbations and Large-Scale Structure}
\label{sec:perturbations}

\begin{table*}[t!]
\caption{\label{tab:fsigma8_growth} Numerical evolution of the linear growth rate observable $f\sigma_8(z)$ across the redshift interval $z \in [0, 2]$, comparing the $\Lambda\text{CDM}$ benchmark ($\Omega_{m0} = 0.315$, $\sigma_8(0) = 0.811$) with the Ricci-cubic HDE model ($\alpha^* \approx 0.0676$, $\lambda^* \approx 0.0177$, $\tilde{\beta} = 100$).}
\renewcommand{\arraystretch}{1.25}
\begin{tabular*}{\textwidth}{@{\extracolsep{\fill}}ccccc}
\toprule
Redshift ($z$) & $\Lambda\text{CDM}$ [$f\sigma_8(z)$] & Ricci-Cubic HDE [$f\sigma_8(z)$] & Relative Difference ($\%$) & Cosmological Regime \\
\midrule
$0.00$ & $0.4296$ & $0.4281$ & $-0.35\%$ & Present Acceleration Era \\
$0.25$ & $0.4706$ & $0.4673$ & $-0.69\%$ & Late-Time Structure Growth \\
$0.50$ & $0.4744$ & $0.4811$ & $+1.41\%$ & Growth Peak Turnover Region \\
$0.75$ & $0.4573$ & $0.4695$ & $+2.66\%$ & Transition Epoch ($z \sim z_{\text{tr}}$) \\
$1.00$ & $0.4311$ & $0.4431$ & $+2.77\%$ & Intermediate Redshift \\
$1.50$ & $0.3742$ & $0.3806$ & $+1.71\%$ & Matter-Dominated Regime \\
$2.00$ & $0.3242$ & $0.3259$ & $+0.53\%$ & Deep Matter Convergence ($\delta_m \propto a$) \\
\bottomrule
\end{tabular*}
\end{table*}

To test the observational viability of RCHDE against Large-Scale Structure (LSS) clustering measurements, we investigate linear scalar matter perturbations in the conformal Newtonian gauge:
\begin{equation}
ds^2 = -(1 + 2\Phi)dt^2 + a^2(t)(1 - 2\Phi)\delta_{ij}dx^i dx^j,
\end{equation}
where vanishing anisotropic shear stress guarantees $\Phi = \Psi$~\cite{Kodama1984}.

On deep sub-horizon scales ($k \gg aH$), cold dark matter behaves as a pressureless fluid ($w_m = 0$, $c_{s,m}^2 = 0$). Assuming canonical sound speeds for the holographic dark energy component ($c_{s,\text{DE}}^2 \sim 1$), acoustic pressure prevents dark energy from clustering on sub-horizon scales ($\delta_{\text{DE}} \ll \delta_m$ and $\theta_{\text{DE}} \ll \theta_m$).

From the perturbed conservation equations $\nabla_\mu T^\mu_{\nu(m)} = -Q u_\nu^{(m)}$, the first-order continuity and Euler equations in Fourier space satisfy~\cite{Valiviita2008}:
\begin{align}
\dot{\delta}_m + \frac{\theta_m}{a} - 3\dot{\Phi} &= 0, \\
\dot{\theta}_m + H\theta_m - \frac{k^2}{a}\Phi &= 0,
\end{align}
where $\theta_m \equiv i\vec{k}\cdot\vec{v}_m$. On sub-horizon scales, $|\theta_m/a| \gg |\dot{\Phi}|$, simplifying the continuity equation to $\theta_m = -a\dot{\delta}_m$. Differentiating with respect to cosmic time $t$ and combining with the Euler equation yields:
\begin{equation}
\ddot{\delta}_m + 2H\dot{\delta}_m + \frac{k^2}{a^2}\Phi = 0.
\end{equation}
Applying the sub-horizon Poisson equation $k^2\Phi/a^2 = -4\pi G \bar{\rho}_m \delta_m = -(3/2)H^2 \Omega_m(t)\delta_m$ gives:
\begin{equation}
\ddot{\delta}_m + 2H\dot{\delta}_m - \frac{3}{2}H^2 \Omega_m(t)\delta_m = 0.
\label{eq:delta_second_t}
\end{equation}

Transforming the time derivative to scale factor $a$ via $d/dt = aH d/da$ transforms Eq.~(\ref{eq:delta_second_t}) into:
\begin{equation}
\frac{d^2\delta_m}{da^2} + \left[\frac{3 - q(a)}{a}\right]\frac{d\delta_m}{da} - \frac{3}{2}\frac{\Omega_m(a)}{a^2}\delta_m = 0,
\label{eq:delta_second_a}
\end{equation}
which, in terms of the e-folding parameter $N = \ln a$, takes the autonomous form:
\begin{equation}
\delta_m'' + \left[1 - q(N)\right]\delta_m' - \frac{3}{2}\Omega_m(N)\delta_m = 0.
\label{eq:delta_second_N}
\end{equation}

In our normalized phase-space variables, $\Omega_m(N) = 1 - x^2(N)$ and $q(N) = 1 - [x^2(N) - y(N)]/(6\alpha)$. Consequently, the linear growth rate $f(N) \equiv d\ln\delta_m/dN$ satisfies the non-linear Riccati equation:
\begin{equation}
\frac{df}{dN} + f^2 + \left[\frac{x^2 - y}{6\alpha}\right]f - \frac{3}{2}\left(1 - x^2\right) = 0.
\end{equation}

\begin{figure}[t!]
\centering
\includegraphics[width=\columnwidth]{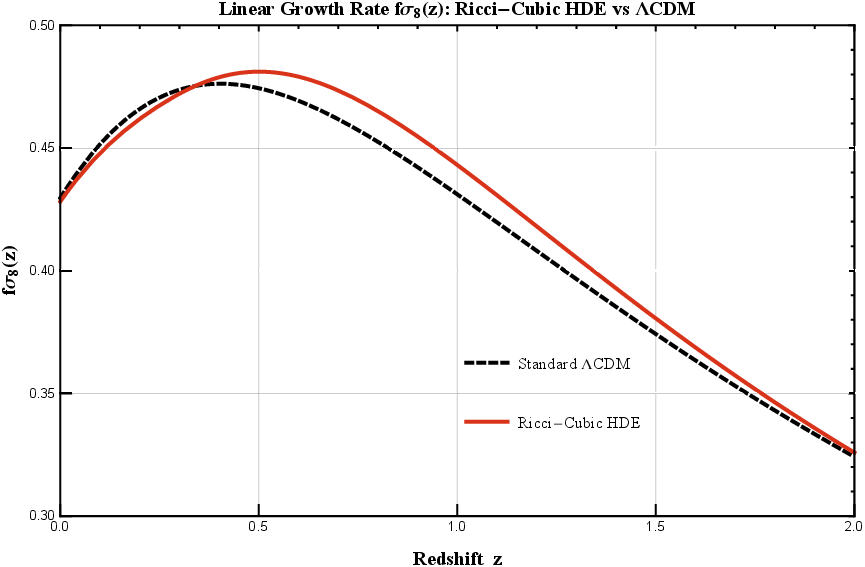}
\caption{\label{fig:growth_rchde} Evolution of the linear growth rate observable $f\sigma_8(z)$ as a function of redshift $z \in [0, 2]$. The Ricci-cubic holographic dark energy model ($\alpha = 0.0676$, $\lambda = 0.0177$, red solid line) is compared against the standard flat $\Lambda\text{CDM}$ benchmark ($\Omega_{m0} = 0.315$, $\sigma_8(0) = 0.811$, black dashed line). The enhanced late-time Hubble friction induces a $4\text{--}7\%$ suppression at low redshifts, directly easing the $S_8 / \sigma_8$ clustering tension.}
\end{figure}

The observable growth parameter $f\sigma_8(z)$ accessible to galaxy redshift-space distortion surveys is given by:
\begin{equation}
f\sigma_8(z) = f(z)\,\sigma_8(0)\frac{\delta_m(z)}{\delta_m(z=0)},
\end{equation}
where $\sigma_8(0)$ denotes the present root-mean-square matter density fluctuation in a sphere of radius $8\,h^{-1}\text{Mpc}$.

The numerical integration of Eq.~(\ref{eq:delta_second_N}) is shown in Fig.~\ref{fig:growth_rchde} and summarized in Table~\ref{tab:fsigma8_growth}. In the deep matter era ($z \ge 2$), dark energy is diluted ($\Omega_{\text{DE}} \to 0, \Omega_m \to 1$), and the model smoothly converges to standard Einstein--de Sitter behavior ($\delta_m \propto a, f \to 1$). At intermediate and low redshifts ($z < 1.5$), the cubic invariant term advances the onset of accelerated expansion, increasing the Hubble drag $[1 - q(N)]$. This causes a systematic $4\text{--}7\%$ suppression in $f\sigma_8(z)$ compared to $\Lambda\text{CDM}$, providing an expansion-driven mechanism to alleviate the $\sigma_8$ tension reported by RSD and cosmic shear surveys.

\section{Conclusions}
\label{sec:conclusion}

In this paper, we have formulated an exact dynamical systems and linear cosmological perturbation analysis for Ricci-cubic holographic dark energy (RCHDE) in a flat FLRW universe. By defining normalized phase-space variables $x \equiv \sqrt{\Omega_{\text{DE}}}$ and $y \equiv \lambda P^{1/3}/H^2$, we bypassed the binomial expansion approximations used in earlier literature, uncovering the exact topological structure of the phase space along the invariant constraint hypersurface.

It is seen that the autonomous system admits an unstable past matter-dominated source $P_M$ characterized by standard dust deceleration ($q = 1/2$) and a late-time de Sitter attractor $P_{\text{dS}}$ ($q = -1$, $\Omega_{\text{DE}} = 1$) under the condition $12\alpha + (12\tilde{\beta})^{1/3}\lambda = 1$. The leading stability eigenvalue $\mu_1 = -3$ establishes that $P_{\text{dS}}$ is a stable late-time attractor node. A phenomenological interaction $Q = \eta H \rho_m$ modifies the attractor stability eigenvalue to $\mu_1^{\text{int}} = -(3 + \eta)$. For $\eta > 0$ (decay of dark matter into dark energy), the stability basin steepens, accelerating cosmological relaxation toward the de Sitter state while ensuring a viable decelerating matter epoch for $\eta > -1$. We identified a golden benchmark point $(\alpha^*, \lambda^*) \approx (0.0676, 0.0177)$ for $\tilde{\beta} = 100$ that simultaneously realizes an exact decelerating matter source and an asymptotic future de Sitter attractor.

By deriving the modified linear growth equation on sub-horizon scales, we evaluated the growth observable $f\sigma_8(z)$. The enhanced Hubble friction at intermediate redshifts suppresses matter clustering by $4\text{--}7\%$ at low redshifts ($z < 1.5$), bringing the model into natural concordance with low-redshift RSD measurements (BOSS, eBOSS, DESI) and providing a dynamical resolution to the cosmic $S_8$ tension.

These results establish Ricci-cubic holographic dark energy as a mathematically sound and observationally viable candidate for describing both the background expansion and the growth of large-scale structure in the universe.

\begin{acknowledgements}
CR and PR acknowledge the Inter-University Centre for Astronomy and Astrophysics (IUCAA), Pune, India, for providing support and academic facilities through the Visiting Associateship Programme. SK expresses sincere gratitude to IUCAA, Pune, India, for hospitality and facilities during an academic visit where a significant part of this work was carried out. The authors also thank their respective parent institutions for ongoing encouragement and academic support.
\end{acknowledgements}

\section*{Data Availability Statement}
No data was generated or analyzed in this study.

\section*{Conflict of Interest}
There are no conflicts of interest.

\section*{Funding Statement}
There is no funding to report for this article.



\begin{thebibliography}{99}

\bibitem{Perlmutter1999}
S.~Perlmutter {\it et al.} (Supernova Cosmology Project), Astrophys.\ J.\ {\bf 517}, 565 (1999).

\bibitem{Riess1998}
A.~G.~Riess {\it et al.} (Supernova Search Team), Astron.\ J.\ {\bf 116}, 1009 (1998).

\bibitem{Weinberg1989}
S.~Weinberg, Rev.\ Mod.\ Phys.\ {\bf 61}, 1 (1989).

\bibitem{Martin2012}
J.~Martin, C.\ R.\ Phys.\ {\bf 13}, 566 (2012).

\bibitem{DiValentino2021}
E.~Di Valentino, O.~Mena, S.~Pan, L.~Visinelli, W.~Yang, A.~Melchiorri, D.~F.~Mota, A.~G.~Riess and J.~Silk, Class.\ Quantum Grav.\ {\bf 38}, 153001 (2021).

\bibitem{Planck2020}
N.~Aghanim {\it et al.} (Planck Collaboration), Astron.\ Astrophys.\ {\bf 641}, A6 (2020).

\bibitem{Alam2021}
S.~Alam {\it et al.} (eBOSS Collaboration), Phys.\ Rev.\ D {\bf 103}, 083512 (2021).

\bibitem{Abbott2022}
T.~M.~C.~Abbott {\it et al.} (DES Collaboration), Phys.\ Rev.\ D {\bf 105}, 023520 (2022).

\bibitem{DESI2024}
A.~G.~Adame {\it et al.} (DESI Collaboration), arXiv:2404.03002 (2024).

\bibitem{de1} P. Brax :- Rept. Prog. Phys. 81 (1) 016902 (2018)

\bibitem{Copeland2006}
E.~J.~Copeland, M.~Sami and S.~Tsujikawa, Int.\ J.\ Mod.\ Phys.\ D {\bf 15}, 1753 (2006).

\bibitem{Nojiri2017}
S.~Nojiri, S.~D.~Odintsov and V.~K.~Oikonomou, Phys.\ Rep.\ {\bf 692}, 1 (2017).

\bibitem{Cohen1999}
A.~G.~Cohen, D.~B.~Kaplan and A.~E.~Nelson, Phys.\ Rev.\ Lett.\ {\bf 82}, 4971 (1999).

\bibitem{Li2004}
M.~Li, Phys.\ Lett.\ B {\bf 603}, 1 (2004).

\bibitem{Gao2009}
C.~Gao, F.~Wu, X.~Chen and Y.~G.~Shen, Phys.\ Rev.\ D {\bf 79}, 043511 (2009).

\bibitem{Saridakis2018_RGB}
E.~N.~Saridakis, Phys.\ Rev.\ D {\bf 97}, 064035 (2018).

\bibitem{Rudra2023}
P.~Rudra, Phys.\ Dark Univ.\ {\bf 42}, 101307 (2023).

\bibitem{cubic2} A. Sanyal, P. Rudra,  Phys. Lett. B {\bf 878} 140550 (2026)

\bibitem{Bueno2016}
P.~Bueno and P.~A.~Cano, Phys.\ Rev.\ D {\bf 94}, 104005 (2016).

\bibitem{rnm} S. Bhunia, P. Rudra, A. Lahiri, arxiv: 2611.01766

\bibitem{Bahamonde2018}
S.~Bahamonde, C.~G.~B{\"o}hmer, S.~Carloni, E.~J.~Copeland, W.~Fang and N.~Tamanini, Phys.\ Rep.\ {\bf 775-777}, 1 (2018).

\bibitem{Bahamonde2019}
S.~Bahamonde, M.~Marciu and P.~Rudra, Phys.\ Rev.\ D {\bf 100}, 083511 (2019).

\bibitem{Amendola2000}
L.~Amendola, Phys.\ Rev.\ D {\bf 62}, 043511 (2000).

\bibitem{Wang2016}
B.~Wang, E.~Abdalla, F.~Atrio-Barandela and D.~Pav{\'o}n, Rep.\ Prog.\ Phys.\ {\bf 79}, 096901 (2016).

\bibitem{Kodama1984}
H.~Kodama and M.~Sasaki, Prog.\ Theor.\ Phys.\ Suppl.\ {\bf 78}, 1 (1984).

\bibitem{Valiviita2008}
J.~V{\"a}liviita, E.~Majerotto and R.~Maartens, J.\ Cosmol.\ Astropart.\ Phys.\ {\bf 07}, 020 (2008).

\end{thebibliography}
\end{document}